\documentclass[aps,prl,pdf,superscriptaddress,amsmath,amssymb,amsfonts,twocolumn,showpacs,nofootinbib]{revtex4-2}

\usepackage{amssymb}
\usepackage{eqnarray,amsmath}
 
\usepackage{graphicx}
\usepackage{epsfig}
\usepackage{dcolumn}
\usepackage{bm}
\usepackage{braket}
\usepackage{amsmath}
\usepackage{balance}
\usepackage{physics}
\usepackage{csquotes}
\usepackage{mathtools}
\usepackage{graphicx,color,xcolor,colortbl}

\usepackage[colorlinks=true,
linkcolor=blue,
filecolor=blue,      
urlcolor=blue,
citecolor=blue]{hyperref}

\usepackage[normalem]{ulem}

\newcommand{\prlsection}[1]{%
  \noindent\textit{#1}---\ \ignorespaces}
\definecolor{Gray}{gray}{0.85}
\definecolor{LightCyan}{rgb}{0.88,1,1}

\newcolumntype{a}{>{\columncolor{Gray}}c}
\newcolumntype{b}{>{\columncolor{white}}c}

\begin{document}
\title{Tunable vortex lattices and supersolid-like properties in rotating binary Bose-Einstein condensates}
\author{M. Schubert}
\email{malte.schubert@fysik.lu.se}
\affiliation{Mathematical Physics and NanoLund, LTH, Lund University, Box 118, 22100 Lund, Sweden}
\author{R. N. Bisset}
\affiliation{Universität Innsbruck, Fakultät für Mathematik, Informatik und Physik, Institut für Experimentalphysik, 6020 Innsbruck, Austria}
\author{S. M. Reimann}
\affiliation{Mathematical Physics and NanoLund, LTH, Lund University, Box 118, 22100 Lund, Sweden}
\begin{abstract}
\noindent For miscible binary bosonic condensates with repulsive interactions, we theoretically analyze the ground states and collective excitations that arise when the system is set rotating. Focusing on two cases depending on the atomic masses of the two species, we observe that a large mass imbalance causes only the heavier species to form a vortex lattice, whereas a homonuclear mixture exhibits vortex lattices in both components. Such vortex lattices act as effective, tunable periodic potentials for the other component, driving supersolid-like density modulations and corresponding excitations.
\end{abstract}

\date{\today}
\maketitle
Collective excitations have long been key to confirming superfluidity \cite{Landau1941,Stringari1996,Madison2000,Pethick2008}. In particular, global phase coherence allows superfluids to host quantized vortices \cite{Matthews1999,Zhou2015,Samson2016}. When time-reversal symmetry is explicitly broken, vortices can also exist in the rotating ground-state~\cite{Feynman1955,Fetter2009}, where they may form vortex clusters~\cite{Madison2000} or arrange themselves into a periodic lattice at faster rotations~\cite{AboShaeer2001}. The excitations of this lattice, known as Tkachenko modes, have been extensively studied~\cite{Baym2003,Coddington2003,Mizushima2004,Simula2005,Simula2010}.

Bosonic mixtures as discussed in the early works~\cite{Ho1996,Myatt1997,Ho1998,Hall1998,Modugno2002} proved pivotal for the foundational detection of vortices~\cite{Matthews1999} mentioned above. The rich variety of quantum phases in multi-component BECs extends, for instance, from early studies of magnetism in spinor gases~\cite{Ho1998} to supersolid-like patterns \cite{Saito2009} alongside quantum droplets ~\cite{Petrov2015,Cabrera2018,Semeghini2018}, and there exist potential applications for interferometric measurements~\cite{Hall1998,Esteve2008}. Depending on the interspecies interactions between the bosonic components, mixtures can be prepared in miscible as well as immiscible regimes~\cite{Ho1996}, where atoms with short-range interactions provide a primary platform~\cite{Dalfovo1999}. While early experiments were conducted mainly with three-dimensional traps,  also quasi-one-~\cite{Hamerer2011,De2014} and recently also quasi-two-dimensional~\cite{Bakkali2021,Geng2025,Liao2026} systems were realized.

In quantum gases with long-range interactions, such as highly magnetic Dy or Er \cite{Lu2011,Kadau2016,Chomaz2023,Chomaz2026}, the $U(1)$ symmetry~\cite{Leggett1970} and the continuous translational symmetry of the condensate can be simultaneously spontaneously broken \cite{Roccuzzo2019,Tanzi2019,Bottcher2019,Chomaz2019}. The resulting supersolid combines superfluid behavior with a lattice-like periodic density order. 
Analyzing the low-lying excitations and splitting of sound modes provides further evidence for supersolidity ~\cite{Tanzi2019B,Guo2019,Natale2019,Hertkorn2019,Norcia2021,Hertkorn2024}. Vortices have recently been detected in supersolids \cite{Casotti2024}, and their coupling to the crystal structure enables rotation as a control knob for supersolidity \cite{Schubert2026}.

Artificial supersolids, on the other hand, exhibit only some of these attributes. In Refs.~\cite{Chauveau2023,Tao2023}, for example, the authors studied a short-range-interacting system in which the lattice structure is imposed by an external periodic potential. Under such conditions, a reduced superfluid fraction was measured. This raises the question of whether simpler configurations of contact-interacting BECs can serve as an alternative platform for exploring supersolid-like properties. In particular, can self-formed vortex lattices provide a suitable framework due to their high tunability and their distinct dispersion?

\begin{figure}
    \centering
    \includegraphics[width=1\linewidth]{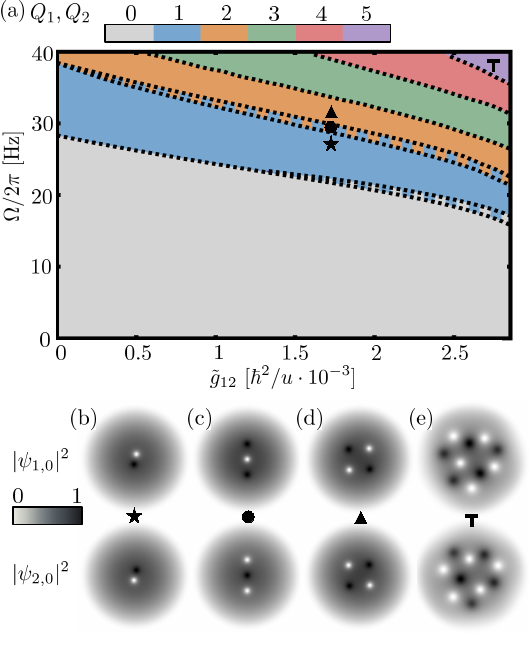}
    \caption{\textbf{Homonuclear Mixture.} (a) Rotating ground-state phase diagram as a function of $\tilde{g}_{12}$ and $\Omega$ for fixed $\tilde{g}_{ii}=3.125\times10^{-3}\hbar^2/u$ for a mixture of two hyperfine states of $^{87}\rm Rb$. The color shows $Q_i$, the number of vortices in each component. In the striped region, the total number of vortices $Q_1+Q_2$ is odd. (b)–(e) Normalized densities for the two components for different parameters from the phase diagram indicated by the symbols in (a).}
\label{fig:Pic2a}
\end{figure}

To answer this question, we study rotating Bose–Bose mixtures interacting via repulsive short-range potentials. We examine how the mass imbalance between the components affects the vortex configurations as a function of rotation frequency and interspecies interaction strength. Furthermore, we analyze the excitations of these vortex states, including Goldstone modes, Tkachenko modes, and superfluid sound. Due to the coupling between the vortex lattices, we identify excitations where both components move in-phase and out-of-phase. Finally, we compare our findings to supersolids, arguing that neither vortex lattices nor coreless vortices constitute a true supersolid, but these systems can still serve as useful models for exploring supersolid behavior.\\
\indent \prlsection{Model}
\begin{figure*}
    \centering
    \includegraphics[width=1\linewidth]{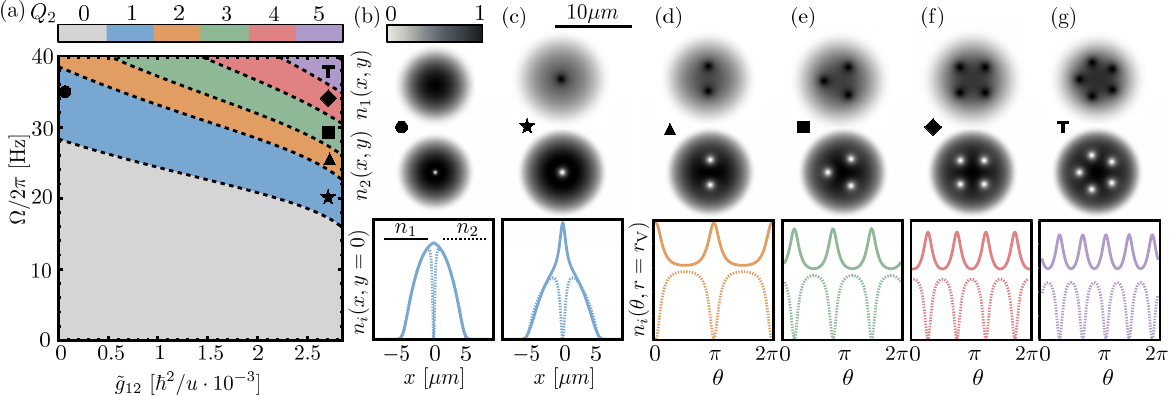}
    \caption{\textbf{Heteronuclear Mixture}. (a) Rotating ground-states as a function of $\tilde{g}_{12}$ and $\Omega$ for fixed $\tilde{g}_{ii}=3.125\times10^{-3}\hbar^2/u$. The color in the phase diagram indicates $Q_2$, the number of vortices in the second component, $^{87}\mathrm{Rb}$. (b)–(g) Normalized densities of $^{23}\mathrm{Na}$ (top row) and $^{87}\mathrm{Rb}$ (middle row) for different parameters from the phase diagram indicated by the symbols. The bottom row shows the rotationally symmetric density taken at $y=0$ for (b) and (c), and the density as a function of the polar angle $\theta$ at a fixed radius $r_{\rm V}$ for (d)–(g), where $r_{\rm V}$ denotes the distance of the vortices from the origin.}
    \label{fig:Pic1}
\end{figure*} 
We start by considering the Gross--Pitaevskii equation for a two-component mixture
\begin{align}
\label{GPE}
    i\hbar\dot{\psi}_i=\left[-\frac{\hbar^2}{2m_i}\Delta+\sum_{k\in x,y,z}V_{i,k}+g_{ii}|\psi_i|^2+g_{12}|\psi_j|^2\right]\psi_i\,\, ,
\end{align}
where $i\neq j\in\{1,2\}$ denote the two components, which in this paper are $^{87}\rm Rb$ and $^{23}\rm Na$, and the trapping potential is given by $V_{i,k}=m_i 2\pi^2f_{i,k}^2\mathbf{r}^2_k$ where $f_{i,k}$ are the the trapping frequencies of component $i$ along direction $k\in\{x,y,z\}$. Here, we assume that the trapping potential is rotationally symmetric and that it is equal for atoms of different components. This can be achieved by tuning the potential so that the trapping frequencies satisfy $f_{i,x}=f_{i,y}$ and $f_{1,x}/f_{2,x}=\sqrt{m_2/m_1}$. Under the condition of strong confinement along the $z$-direction, $f_{i,z}\gg f_{i,x},f_{i,y}$, we can integrate out this coordinate by assuming that the wavefunctions factorize as $\psi_i=\psi_{i,z}\psi_{i,2\rm D}$. In general, $\psi_{i,z}$ can be found by using a variational approach $\psi_{i,z} = \pi^{-1/4}a_{i}^{-1/2} \exp( -z^2/(2a_{i}^2))$ and minimizing the total energy with respect to the lengths $a_{i}$ \cite{Kirkby2024}. However, as long as the trapping energy dominates over the interaction energy it is reasonable to assume $a_{i}=\sqrt{\hbar/(2\pi m_if_{i,z})}$. This quasi-two-dimensional approximation is valid as long as $a_s/a_i\ll1$ with the s-wave scattering length $a_s$ \cite{Petrov2001}, equivalent to $\tilde{g}_{ii}\ll2\sqrt{2\pi}\hbar^2/m_i$. Upon integration, we obtain the modified interaction constants $\tilde{g}_{ij}=g_{i,j}\int dz |\psi_{i,z}|^2|\psi_{j,z}|^2=g_{i,j}/\sqrt{\pi a_{i}^2+\pi a_j^2}$. Thus, we can tune the effective interactions $\tilde{g}_{ij}$ by varying the confinement strength in addition to tuning them via Feshbach resonances \cite{Chin2010}. With these definitions, $\psi_{i,2\rm D}$ is normalized with respect to the number of particles in component $i$ which we set to $4\times10^3$ particles per component. Throughout the paper, we assume that the two components interact repulsively, but are in the miscible regime ($\tilde{g}_{12}^2 < \tilde{g}_{11}\tilde{g}_{22}$), and the trapping frequencies $f_{i,k}=\sqrt{87 u/m_i}\times 150 \rm Hz$ with the atomic mass unit $u$. We consider the traps rotating at frequency $\boldsymbol\Omega=\Omega \mathbf{e}_z$, which can be effectively described in the rotating frame, adding the term $-\Omega \hat{L}_z\psi_i$ to the right-hand-side of Eq.~\eqref{GPE}. The excitation frequencies $\omega$ can be obtained by solving the Bogoliubov--de Gennes equations, which are derived by inserting $\psi_i(\mathbf{r},t)=\exp(-i\mu t/\hbar)[\psi_{i,0}+u_i\exp(i\omega t)+v_i^*\exp(-i\omega t)]$, where $\psi_{i,0}$ denotes the rotating ground-state, into Eq.~\eqref{GPE} and collecting terms that are linear in the quasiparticle amplitudes $u_i(\mathbf{r})$ and $v_i(\mathbf{r})$ \cite{Shimodaira2010,Ishino2013}. Upon solving the resulting eigenvalue problem, we can calculate the dynamics of each mode from the eigenfunctions by $\delta n_i = 2\mathrm{Re}\!\left[(\psi_{i,0}^*u_{i} + \psi_{i,0}v_{i})e^{i \omega t}\right]$.\\
\indent \prlsection{Vortex nucleation} It is well known that vortices nucleate in the condensate when the rotation frequency exceeds a critical value, known as Landau's critical velocity of superfluidity \cite{Landau1941}. For the paradigmatic rotating bucket experiment of a single-component superfluid in a cylinder with radius $R$, the critical rotation frequency for a single vortex is
\begin{align}
\label{CriticalRot}
    \Omega_c=\frac{\hbar}{mR^2}\ln\left( \frac{1.464 R}{\xi}\right)\,\, ,
\end{align}
where $n$ is the particle density and $\xi=\sqrt{\hbar^2/(2mgn)}$ is the healing length \cite{Pitaevskii1961}, setting the length scale of the vortex core. The critical rotation frequency becomes smaller with increasing $m$ for $R\gg\xi$, shifting to smaller values for heavier atoms \cite{Caldara2022}, and decreases monotonically with the healing length. Although this expression applies strictly to a rotating bucket, we expect the parameter dependence to remain qualitatively similar to that of a harmonic trap. \\
\indent \prlsection{Heteronuclear mixtures} First, we assume a heteronuclear mixture of $^{23}\mathrm{Na}$ ($i=1$) and $^{87}\mathrm{Rb}$ ($i=2$). Quasi-two-dimensional Bose–Einstein condensation of this mixture was recently achieved in Ref.~\cite{Liao2026}. We study the ground-state of the system as a function of two parameters, $\Omega$ and $\tilde{g}_{12}$, and the phase diagram is presented in Fig.~\ref{fig:Pic1}(a) obtained from propagating Eq.~\ref{GPE} in imaginary time. The color shows the number of vortices of the second component $Q_2$. Because of the large mass imbalance, only the heavier component nucleates vortices, while the lighter component has no topological charge, $Q_1=0$. This behaviour is consistent with Eq.~\eqref{CriticalRot}. The non-rotating system becomes immiscible for $\tilde{g}_{12}\lesssim 2.95\times10^{-3}\hbar^2/u$, obtained numerically. Vortex-lattice symmetry breaking may lower this threshold, but all states in Fig.~\ref{fig:Pic2a} remain miscible. For two-component condensates, the size of the vortex core is given by the interspecies healing length \cite{Wheeler2021}, reading as
\begin{align}
\xi=\frac{\hbar}{\sqrt{2}}\left(G_1+G_2-\sqrt{\left(G_1-G_2\right)^2+\frac{4\tilde{g}^2_{12}}{\tilde{g}_{11}\tilde{g}_{22}}G_1G_2}\right)^{-\frac{1}{2}},   
\end{align}
where we have defined $G_i=\tilde{g}_{ii}m_i\bar{n}_{i}$ and $\bar{n}_{i}$ is the density at the position of the vortex. The interspecies healing length increases with  $\tilde{g}_{12}$, which is reflected by the widening of the vortex-core size, see Fig.~\ref{fig:Pic1}(b)-(c). This shifts the critical rotation frequency for the creation of vortices in Fig.~\ref{fig:Pic1} to smaller values, which agrees well with Eq.~\eqref{CriticalRot}. For larger $\tilde{g}_{12}$, corresponding to stronger intercomponent repulsion between the two components, it is also energetically favorable for the lighter component to fill the vortex core of the heavier component. Consequently, for larger values of $\Omega$ and strong repulsion, crystal-like structures with multiple density modulations emerge in the lighter component $n_1$, clearly visible from the density maxima in Fig.~\ref{fig:Pic1}(d)-(g). These states are also known as coreless vortices \cite{Leanhardt2003}, because the total density $n_1+n_2$ has no core structure, despite a $2\pi$-winding of the global phase. As in supersolids, these modulations appear spontaneously and break the rotational symmetry of the system for $Q_2>1$. In contrast to a single-component vortex lattice, the coreless vortices have a non-unity contrast $\mathcal{C}=(n_{\rm max}-n_{\rm min})/(n_{\rm max}+n_{\rm min})$, see the solid line in the lowest panels in Fig.~\ref{fig:Pic1}(d)-(g), that can be tuned from $\mathcal{C}=0$ for $\tilde{g}_{12}=0$ to $\mathcal{C}=1$ in the immiscible regime.\\
\indent \prlsection{Homonuclear mixtures} 
In the case of a homonuclear mixture, $m_1=m_2$, we find that both components nucleate vortices simultaneously, see Fig.~\ref{fig:Pic2a} which shows the critical rotation frequencies and density profiles of states with $Q_i$ vortices. Due to the repulsive interactions, for large $\tilde{g}_{12}$, the vortex lattices of the two components are shifted such that vortices and density-peaks locate at complementary positions. In other words, a density maximum in one component coincides with a vortex in the other, see for example Fig.~\ref{fig:Pic2a}(e) for a state with $Q_i=5$. By contrast, for weaker intercomponent interactions, vortices may nucleate in both components at the same position to minimize the energy. This is particularly relevant for all states having a vortex at the center of the trap, which are energetically favoured over off-centered vortices. As a result, we also observe asymmetric states in which the number of vortices in the two equivalent components is unequal, as indicated by the striped regions in the phase diagram, Fig.~\ref{fig:Pic2a}(a). In the blue/orange region, where $Q_1+Q_2=3$, the state with one central vortex in one component and two off-center vortices in the other component (Fig.~\ref{fig:Pic2a}(c)) is energetically favoured over the states with each one off-center vortex (Fig.~\ref{fig:Pic2a}(b)) and the state with each two off-centered vortices (Fig.\ref{fig:Pic2a}(d)). By component-exchange symmetry, this asymmetric state is degenerate with the state where $Q_1$ and $Q_2$ are interchanged. We find another asymmetric state with $Q_1+Q_2=1$ (gray/blue-region). However, this state occurs only for interactions larger than a critical inter-component interaction strength ($g_{12}\approx1.35\times 10^{-3}\hbar^2/u$). For weaker interactions, there is either a single central vortex in both components or $Q_1=Q_2=0$. \\
\begin{figure*}
    \centering
    \includegraphics[width=1\linewidth]{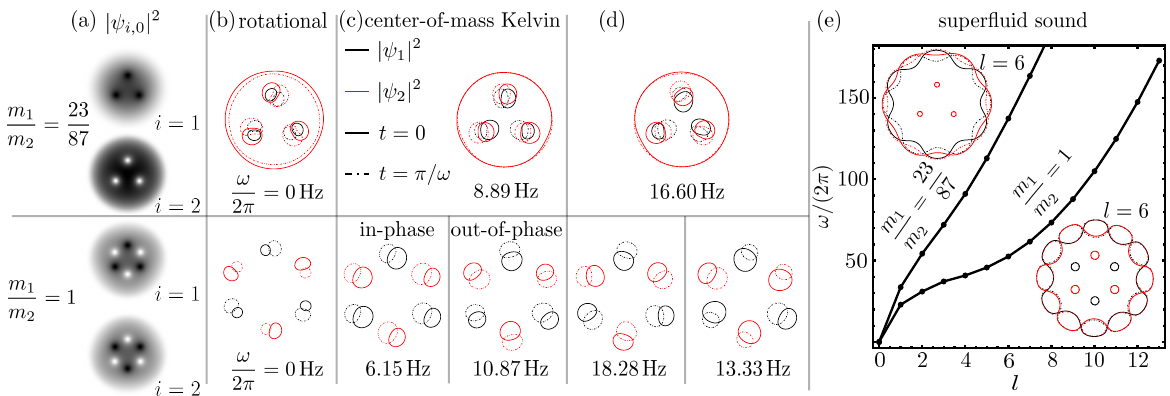}
    \caption{\textbf{Excitations}. (a) Rotating ground-states for $\Omega/(2\pi)=29.06\,\rm Hz$ and $\tilde{g}_{12}=2.76\times10^{-3}\hbar^2/u$. Other parameters as in Fig.~\ref{fig:Pic1}. For the upper row shows (heteronuclear mixture) this corresponds to $3$ vortices in the heavier component and no vortex in the lighter component. The lower row depicts the homonuclear mixture, with three vortices in each component. (b)-(d) Dynamics of selected modes. We show the isolines of the density for $70\%$ of the peak densities. (e) Dispersion relation of the superfluid sound modes. The azimuthal node number $l$ is determined from the nodes in the density fluctuations. The inset plots the time evolution of the $l=6$ mode, with density contours at $20\%$ of the peak densites.}
    \label{fig:Pic3}
\end{figure*} 
\prlsection{Excitations} In the following, we study the collective excitations that arise in such a rotating two-component mixture. Although vortices per se are collective excitations, in this paper, they always emerge as ground-states under rotation. Accordingly, we calculate the excitations arising from the resulting vortex lattice. We consider two cases: a heteronuclear mixture with three vortices in the heavier component ($Q_1=0$ and $Q_2=3$), and a homonuclear mixture with three vortices in each component ($Q_1=Q_2=3$). The corresponding rotating ground-state densities are presented Fig.~\ref{fig:Pic3}(a). Upon solving the Bogoliubov-de Gennes equations numerically, we use the resulting eigenfunctions $u_i,v_i$ to calculate the time evolution from Eq.~\eqref{GPE}, and show snapshots at two times in Fig.~\ref{fig:Pic3}(b)-(e) to visualize the nature of each mode. We observe two independent Goldstone modes originating from the spontaneously broken $U(1)\times U(1)$ symmetry of the binary condensate. Additionally, a zero-energy mode arises from the spontaneously broken rotational symmetry, which shifts the total density along the azimuthal direction \cite{Polkinghorne2021}, see Fig.~\ref{fig:Pic3}(b). As shown in Ref. \cite{Watanabe2013}, this mode is not an independent Goldstone mode as it is tied to the $U(1)$ phase mode. The corresponding out-of-phase mode is gaped and a total of four zero-energy modes can only be observed for $\tilde{g}_{12}=0$.\\ 
\indent We can further distinguish between two different kinds of sound modes: Excitations of the vortex lattice, also known as Tkachenko modes (Fig.~\ref{fig:Pic3}(c)-(d)) \cite{Simula2005}, and superfluid modes (Fig.~\ref{fig:Pic3}(e)). The low-lying Tkachenko modes primarily affect the position of the vortex lattice, while the superfluid sound modes affect the unmodulated outer part of the condensate and leave the positions of the vortices unchanged. We can define an azimuthal node number $l$ for the superfluid sound from the nodes of density fluctuations. The corresponding dispersion relation is plotted in Fig.~\ref{fig:Pic3}(e). We show only the dispersion of the out-of-phase modes. The strong repulsive interactions place the in-phase branch at significantly higher energies. In contrast to the heteronuclear mixture, the dispersion relation of the homonuclear mixture is significantly bent at azimuthal node numbers that resemble the periodicity of the vortex lattice, see inset for the mode with $l=6$. The time evolution also shows that, in our parameter regime, the Tkachenko modes and the superfluid modes are uncoupled. For the heteronuclear mixture, we observe a single class of Tkachenko modes. In the homonuclear case, we find two classes of Tkachenko modes, of which the one causes an in-phase motion of the two components, and the other an out-of-phase oscillation \cite{Woo2007,Yoshino2019}. As examples, we show the lowest Tkachenko mode, the center-of-mass Kelvin mode in Fig.~\ref{fig:Pic3}(c) and one higher-lying Tkachenko mode in Fig.~\ref{fig:Pic3}(d). Ref.~\cite{Baym2004} established that the decoupling of superfluid and Tkachenko modes is characteristic for incompressible quantum fluids. Despite the finite size of our system and the harmonic trapping potential resulting in a compressible fluid, the motion of the vortices and the bulk appear decoupled, as seen from the dynamics of the density fluctuations. This separation permits a two-fluid hydrodynamic description analogous to that established for supersolid phases \cite{Heinonen2019,Madhusudan2026}. The occurrence of in-phase and out-of-phase modes, on the other hand, is a well known feature of two-component quantum systems, such as in diatomic crystals \cite{Woods1960} and binary supersolids \cite{Kirkby2024}.\\
\indent \prlsection{Connection to Supersolidity} Let us here explicitly highlight the close relation between the coreless vortices and supersolids. Both vortex nucleation and core filling represent a spontaneous periodic density modulation. In addition, much like in supersolids, there exist two distinct excitation branches resulting from the two broken symmetries \cite{Leggett1970,Hertkorn2024}. In the mass-imbalanced mixture, the lighter component exhibits density modulations, as in a single-component supersolid. The homonuclear condensate forms a lattice in both components, giving rise to excitations characteristic of binary supersolids. While it is well known that supersolids typically require long-range interacting bosons, the system considered here contains only short-range particle-particle interactions. Intriguingly, the long-range interactions emerging from the vortex interplay, reading as $U(r)\propto-\ln r/ \xi$ \cite{Pethick2008,Eto2011}, give rise to the long-range order of the vortex lattice and the density modulations. In contrast to an optical lattice, whose low-momentum excitations are typically linear in the momentum, in a vortex-lattice potential, quadratic and linear dispersions at long wavelengths coexist for the in-phase and out-of-phase modes, respectively \cite{Oktel2006}.\\ 
\indent Despite the seemingly clear signatures of supersolidity, the system introduced in this Letter is not a supersolid in the thermodynamic sense. As such, it must constitute a true phase, including a well-defined thermodynamic limit. Here, we define the thermodynamic limit by keeping the peak densities $\max n_i$ fixed and taking $N_i\rightarrow \infty$ and $2\pi f_{i,\{x,y\}}-\Omega\rightarrow 0$. The latter condition arises from the centrifugal instability \cite{Bretin2004}. From Eq.~\eqref{CriticalRot}, it is evident that in this limit $\Omega_c\rightarrow 0$ for both components, and thus extending each state from Fig.~\ref{fig:Pic1} to the thermodynamic limit alters the topology of the system by nucleating vortices in the lighter component. In fact, we obtain a divergence of $Q_i$ in this limit, which is also in good agreement with Feynman's relation, stating that $Q\propto \Omega R^2$ for the rotating bucket \cite{Feynman1955}. Only in the case of identical components this thermodynamic limit exists, so that the state is well-described as a thermodynamic state.\\
\indent \prlsection{Conclusion and outlook} We investigated the ground-state phase diagram and the excitation spectrum of a repulsive, rotating bosonic mixture. Depending on the mass ratio of the two components, vortex lattices either nucleate primarily in the heavier component, or in both components when the masses are equal. We used Bogoliubov theory to study the excitation spectrum, revealing a rich spectrum of modes, including superfluid and Tkachenko modes, including in-phase and out-of-phase oscillations arising from the coupling between two vortex lattices.\\ 
\indent Since the vortex lattices induce an effective periodic potential analogous to an optical lattice, the emerging density modulations share some important properties with supersolids such as dual sound modes and a reduced superfluid fraction. Unlike in single-component dipolar supersolids confined in a harmonic trap \cite{Hertkorn2019}, the two sound branches are largely decoupled in our system. We have introduced the interspecies interaction strength as a tuning parameter for the contrast $\mathcal{C}$ of the density modulations. As such, these states may serve as a platform to probe supersolid excitations, e.g. the shear modulus \cite{Senerath2025} and dual sound modes, as well as the dynamics of the zero-energy Goldstone mode \cite{Guo2019}. The mass ratio of the two components can emulate single-component supersolids for $m_1/m_2\neq1$ and binary supersolids in homonuclear mixtures. An additional imbalance between the two components, either in particle number or intraspecies interactions, provides further tuning parameters for controlling the supersolid-like properties.\\ 
\indent \prlsection{Acknowledgments} M.S. and S.M.R. acknowledge financial support from the Knut and Alice Wallenberg Foundation (Grant No. KAW2023.0322) and the Swedish Research Council (Grant No. 2022-03654 VR) and stimulating discussions with Tiziano Arnone Cardinale, Balázs Bonifert, Deepak Gaur and Koushik Mukherjee. This research was funded in whole or in part by the Austrian Science Fund (FWF) [10.55776/TAI1187925].
\bibliography{reference}  

@book{Pethick2008,
  author    = {Pethick, C. J. and Smith, H.},
  title     = {{Bose-Einstein Condensation in Dilute Gases}},
  edition   = {2nd},
  publisher = {Cambridge University Press},
  year      = {2008},
  address   = {Cambridge, UK},
  isbn      = {978-0-521-84651-6}
}

@article{Tanzi2019B,
  author  = {Tanzi, L. and Roccuzzo, S. M. and Lucioni, E. and Fam{\`{a}}, F. and Fioretti, A. and Gabbanini, C. and Modugno, G. and Recati, A. and Stringari, S.},
  title   = {Supersolid symmetry breaking from compressional oscillations in a dipolar quantum gas},
  journal = {Nature},
  year    = {2019},
  volume  = {574},
  pages   = {382--385},
  doi     = {10.1038/s41586-019-1568-6},
  url = {https://www.nature.com/articles/s41586-019-1568-6}
}

@article{Lu2011,
  title = {Strongly Dipolar Bose-Einstein Condensate of Dysprosium},
  author = {Lu, Mingwu and Burdick, Nathaniel Q. and Youn, Seo Ho and Lev, Benjamin L.},
  journal = {Phys. Rev. Lett.},
  volume = {107},
  issue = {19},
  pages = {190401},
  numpages = {5},
  year = {2011},
  month = {Oct},
  publisher = {American Physical Society},
  doi = {10.1103/PhysRevLett.107.190401},
  url = {https://link.aps.org/doi/10.1103/PhysRevLett.107.190401}
}

@article{Cabrera2018,
  author  = {Cabrera, C. R. and Tanzi, L. and Sanz, J. and Naylor, B. and Thomas, P. and Cheiney, P. and Tarruell, L.},
  title   = {Quantum liquid droplets in a mixture of Bose-Einstein condensates},
  journal = {Science},
  volume  = {359},
  number  = {6373},
  pages   = {301--304},
  year    = {2018},
  doi     = {10.1126/science.aao5686}
  }

@article{Chomaz2023,
  author  = {Chomaz, Lauriane and Ferrier-Barbut, Igor and Ferlaino, Francesca
             and Laburthe-Tolra, Bruno and Lev, Benjamin L. and Pfau, Tilman},
  title   = {Dipolar Physics: A Review of Experiments with Magnetic Quantum Gases},
  journal = {Reports on Progress in Physics},
  volume  = {86},
  number  = {2},
  pages   = {026401},
  year    = {2023},
  doi     = {10.1088/1361-6633/aca814}
}

@article{Norcia2021,
  author  = {Norcia, Matthew A. and Politi, Claudia and Klaus, Lauritz
             and Poli, Elena and Sohmen, Maximilian and Mark, Manfred J.
             and Bisset, Russell N. and Santos, Luis and Ferlaino, Francesca},
  title   = {Two-Dimensional Supersolidity in a Dipolar Quantum Gas},
  journal = {Nature},
  volume  = {596},
  pages   = {357--361},
  year    = {2021},
  doi     = {10.1038/s41586-021-03725-7}
}

@article{Chomaz2026,
  author  = {Chomaz, Lauriane},
  title   = {Quantum-Stabilized States in Magnetic Dipolar Quantum Gases},
  journal = {Annual Review of Condensed Matter Physics},
  volume  = {17},
  pages   = {47--70},
  year    = {2026},
  doi     = {10.1146/annurev-conmatphys-061125-032048}
}

@article{Pitaevskii1961,
  author  = {Pitaevskii, L. P.},
  title   = {Vortex lines in an imperfect Bose gas},
  journal = {Zhurnal Eksperimental'noi i Teoreticheskoi Fiziki},
  volume  = {40},
  pages   = {646--649},
  year    = {1961}
}

@article{Modugno2002,
  title = {Two Atomic Species Superfluid},
  author = {Modugno, G. and Modugno, M. and Riboli, F. and Roati, G. and Inguscio, M.},
  journal = {Phys. Rev. Lett.},
  volume = {89},
  issue = {19},
  pages = {190404},
  numpages = {4},
  year = {2002},
  month = {Oct},
  publisher = {American Physical Society},
  doi = {10.1103/PhysRevLett.89.190404},
  url = {https://link.aps.org/doi/10.1103/PhysRevLett.89.190404}
}

@article{Semeghini2018,
  title = {Self-Bound Quantum Droplets of Atomic Mixtures in Free Space},
  author = {Semeghini, G. and Ferioli, G. and Masi, L. and Mazzinghi, C. and Wolswijk, L. and Minardi, F. and Modugno, M. and Modugno, G. and Inguscio, M. and Fattori, M.},
  journal = {Phys. Rev. Lett.},
  volume = {120},
  issue = {23},
  pages = {235301},
  numpages = {5},
  year = {2018},
  month = {Jun},
  publisher = {American Physical Society},
  doi = {10.1103/PhysRevLett.120.235301},
  url = {https://link.aps.org/doi/10.1103/PhysRevLett.120.235301}
}

@article{Myatt1997,
  title = {Production of Two Overlapping Bose-Einstein Condensates by Sympathetic Cooling},
  author = {Myatt, C. J. and Burt, E. A. and Ghrist, R. W. and Cornell, E. A. and Wieman, C. E.},
  journal = {Phys. Rev. Lett.},
  volume = {78},
  issue = {4},
  pages = {586--589},
  numpages = {0},
  year = {1997},
  month = {Jan},
  publisher = {American Physical Society},
  doi = {10.1103/PhysRevLett.78.586},
  url = {https://link.aps.org/doi/10.1103/PhysRevLett.78.586}
}

@article{Schubert2026,
  title = {{Vorticity-Crystalline Order Coupling in Supersolids: Excitations and Reentrant Phases}},
  author = {Schubert, M. and Mukherjee, K. and St{\"u}rmer, P. and Reimann, S. M.},
  journal = {Phys. Rev. Lett.},
  volume = {136},
  issue = {18},
  pages = {183401},
  numpages = {10},
  year = {2026},
  month = {May},
  publisher = {American Physical Society},
  doi = {10.1103/gqlr-bgj8},
  url = {https://link.aps.org/doi/10.1103/gqlr-bgj8}
}

@article{Dalfovo1999,
  title = {{Theory of Bose-Einstein condensation in trapped gases}},
  author = {Dalfovo, Franco and Giorgini, Stefano and Pitaevskii, Lev P. and Stringari, Sandro},
  journal = {Rev. Mod. Phys.},
  volume = {71},
  issue = {3},
  pages = {463--512},
  numpages = {0},
  year = {1999},
  month = {Apr},
  publisher = {American Physical Society},
  doi = {10.1103/RevModPhys.71.463},
  url = {https://link.aps.org/doi/10.1103/RevModPhys.71.463}
}

@article{Liao2026,
  title = {{Preparation of a quasi-two-dimensional Bose mixture of ultracold $^{23}\mathrm{Na}$ and $^{87}\mathrm{Rb}$ atoms}},
  author = {Liao, Ji-Kai and Zhang, Hao-Ran and Yu, Xiao-Rong and Qi, Ya-Qun and Guo, Yi-Cheng and Zhao, Bo and Rui, Jun and Pan, Jian-Wei},
  journal = {Phys. Rev. A},
  volume = {114},
  issue = {2},
  pages = {023303},
  numpages = {13},
  year = {2026},
  month = {Aug},
  publisher = {American Physical Society},
  doi = {10.1103/tr78-m3jb},
  url = {https://link.aps.org/doi/10.1103/tr78-m3jb}
}

@article{Bakkali2021,
  title = {{Realization of a Townes Soliton in a Two-Component Planar Bose Gas}},
  author = {Bakkali-Hassani, B. and Maury, C. and Zou, Y.-Q. and Le Cerf, {\'E}. and Saint-Jalm, R. and Castilho, P. C. M. and Nascimbene, S. and Dalibard, J. and Beugnon, J.},
  journal = {Phys. Rev. Lett.},
  volume = {127},
  issue = {2},
  pages = {023603},
  numpages = {6},
  year = {2021},
  month = {Jul},
  publisher = {American Physical Society},
  doi = {10.1103/PhysRevLett.127.023603},
  url = {https://link.aps.org/doi/10.1103/PhysRevLett.127.023603}
}

@article{Hamerer2011,
  title = {{Generation of Dark-Bright Soliton Trains in Superfluid-Superfluid Counterflow}},
  author = {Hamner, C. and Chang, J. J. and Engels, P. and Hoefer, M. A.},
  journal = {Phys. Rev. Lett.},
  volume = {106},
  issue = {6},
  pages = {065302},
  numpages = {4},
  year = {2011},
  month = {Feb},
  publisher = {American Physical Society},
  doi = {10.1103/PhysRevLett.106.065302},
  url = {https://link.aps.org/doi/10.1103/PhysRevLett.106.065302}
}

@article{De2014,
  title = {{Quenched binary Bose-Einstein condensates: Spin-domain formation and coarsening}},
  author = {De, S. and Campbell, D. L. and Price, R. M. and Putra, A. and Anderson, Brandon M. and Spielman, I. B.},
  journal = {Phys. Rev. A},
  volume = {89},
  issue = {3},
  pages = {033631},
  numpages = {6},
  year = {2014},
  month = {Mar},
  publisher = {American Physical Society},
  doi = {10.1103/PhysRevA.89.033631},
  url = {https://link.aps.org/doi/10.1103/PhysRevA.89.033631}
}

@article{Hall1998,
  title = {{Measurements of relative phase in two-Component Bose-Einstein Condensates}},
  author = {Hall, D. S. and Matthews, M. R. and Wieman, C. E. and Cornell, E. A.},
  journal = {Phys. Rev. Lett.},
  volume = {81},
  issue = {8},
  pages = {1543--1546},
  numpages = {0},
  year = {1998},
  month = {Aug},
  publisher = {American Physical Society},
  doi = {10.1103/PhysRevLett.81.1543},
  url = {https://link.aps.org/doi/10.1103/PhysRevLett.81.1543}
}

@article{Esteve2008,
  author  = {Est{\`e}ve, J. and Gross, C. and Weller, A. and Giovanazzi, S. and Oberthaler, M. K.},
  title   = {{Squeezing and entanglement in a Bose--Einstein condensate}},
  journal = {Nature},
  year    = {2008},
  volume  = {455},
  number  = {7217},
  pages   = {1216--1219},
  doi     = {10.1038/nature07332},
  url     = {https://doi.org/10.1038/nature07332}
}

@article{Chauveau2023,
  title = {Superfluid Fraction in an Interacting Spatially Modulated {Bose-Einstein} Condensate},
  author = {Chauveau, G. and Maury, C. and Rabec, F. and Heintze, C. and Brochier, G. and Nascimbene, S. and Dalibard, J. and Beugnon, J. and Roccuzzo, S. M. and Stringari, S.},
  journal = {Phys. Rev. Lett.},
  volume = {130},
  issue = {22},
  pages = {226003},
  numpages = {6},
  year = {2023},
  month = {Jun},
  publisher = {American Physical Society},
  doi = {10.1103/PhysRevLett.130.226003},
  url = {https://link.aps.org/doi/10.1103/PhysRevLett.130.226003}
}

@article{Tao2023,
  title = {Observation of Anisotropic Superfluid Density in an Artificial Crystal},
  author = {Tao, J. and Zhao, M. and Spielman, I. B.},
  journal = {Phys. Rev. Lett.},
  volume = {131},
  issue = {16},
  pages = {163401},
  numpages = {6},
  year = {2023},
  month = {Oct},
  publisher = {American Physical Society},
  doi = {10.1103/PhysRevLett.131.163401},
  url = {https://link.aps.org/doi/10.1103/PhysRevLett.131.163401}
}

@article{Leggett1970,
  title = {Can a Solid Be {"Superfluid"}?},
  author = {Leggett, A. J.},
  journal = {Phys. Rev. Lett.},
  volume = {25},
  issue = {22},
  pages = {1543--1546},
  numpages = {0},
  year = {1970},
  month = {Nov},
  publisher = {American Physical Society},
  doi = {10.1103/PhysRevLett.25.1543},
  url = {https://link.aps.org/doi/10.1103/PhysRevLett.25.1543}
}

@article{Tanzi2019,
  title = {Observation of a Dipolar Quantum Gas with Metastable Supersolid Properties},
  author = {Tanzi, L. and Lucioni, E. and Fam\`a, F. and Catani, J. and Fioretti, A. and Gabbanini, C. and Bisset, R. N. and Santos, L. and Modugno, G.},
  journal = {Phys. Rev. Lett.},
  volume = {122},
  issue = {13},
  pages = {130405},
  numpages = {6},
  year = {2019},
  month = {Apr},
  publisher = {American Physical Society},
  doi = {10.1103/PhysRevLett.122.130405},
  url = {https://link.aps.org/doi/10.1103/PhysRevLett.122.130405}
}

@article{Bottcher2019,
  title = {Transient Supersolid Properties in an Array of Dipolar Quantum Droplets},
  author = {B\"ottcher, Fabian and Schmidt, Jan-Niklas and Wenzel, Matthias and Hertkorn, Jens and Guo, Mingyang and Langen, Tim and Pfau, Tilman},
  journal = {Phys. Rev. X},
  volume = {9},
  issue = {1},
  pages = {011051},
  numpages = {7},
  year = {2019},
  month = {Mar},
  publisher = {American Physical Society},
  doi = {10.1103/PhysRevX.9.011051},
  url = {https://link.aps.org/doi/10.1103/PhysRevX.9.011051}
}

@article{Chomaz2019,
  title = {Long-Lived and Transient Supersolid Behaviors in Dipolar Quantum Gases},
  author = {Chomaz, L. and Petter, D. and Ilzh\"ofer, P. and Natale, G. and Trautmann, A. and Politi, C. and Durastante, G. and van Bijnen, R. M. W. and Patscheider, A. and Sohmen, M. and Mark, M. J. and Ferlaino, F.},
  journal = {Phys. Rev. X},
  volume = {9},
  issue = {2},
  pages = {021012},
  numpages = {12},
  year = {2019},
  month = {Apr},
  publisher = {American Physical Society},
  doi = {10.1103/PhysRevX.9.021012},
  url = {https://link.aps.org/doi/10.1103/PhysRevX.9.021012}
}

@article{Kadau2016,
  author  = {Kadau, Holger and Schmitt, Matthias and Wenzel, Matthias
             and Wink, Clarissa and Maier, Thomas
             and Ferrier-Barbut, Igor and Pfau, Tilman},
  title   = {Observing the Rosensweig Instability of a Quantum Ferrofluid},
  journal = {Nature},
  volume  = {530},
  number  = {7589},
  pages   = {194--197},
  year    = {2016},
  doi     = {10.1038/nature16485}
}

@article{Guo2019,
  author  = {Guo, Mingyang and B{\"o}ttcher, Fabian and Hertkorn, Jens and Schmidt, Jan-Niklas and Wenzel, Matthias and B{\"u}chler, Hans Peter and Langen, Tim and Pfau, Tilman},
  title   = {The low-energy {Goldstone} mode in a trapped dipolar supersolid},
  journal = {Nature},
  volume  = {574},
  pages   = {386--389},
  year    = {2019},
  doi     = {10.1038/s41586-019-1569-5}
}

@article{Landau1941,
  author  = {Landau, L. D.},
  title   = {Theory of the Superfluidity of {Helium II}},
  journal = {Journal of Physics (USSR)},
  volume  = {5},
  pages   = {71--90},
  year    = {1941}
}

@article{Senerath2025,
  title = {Anomalous dispersion of shear waves in dipolar supersolids},
  author = {Senarath Yapa, P. and Bland, T.},
  journal = {Phys. Rev. A},
  volume = {112},
  issue = {2},
  pages = {L021303},
  numpages = {8},
  year = {2025},
  month = {Aug},
  publisher = {American Physical Society},
  doi = {10.1103/xz57-52ft},
  url = {https://link.aps.org/doi/10.1103/xz57-52ft}
}

@article{Leanhardt2003,
  title = {Coreless Vortex Formation in a Spinor {Bose-Einstein} Condensate},
  author = {Leanhardt, A. E. and Shin, Y. and Kielpinski, D. and Pritchard, D. E. and Ketterle, W.},
  journal = {Phys. Rev. Lett.},
  volume = {90},
  issue = {14},
  pages = {140403},
  numpages = {4},
  year = {2003},
  month = {Apr},
  publisher = {American Physical Society},
  doi = {10.1103/PhysRevLett.90.140403},
  url = {https://link.aps.org/doi/10.1103/PhysRevLett.90.140403}
}

@article{Hertkorn2019,
  title = {Fate of the Amplitude Mode in a Trapped Dipolar Supersolid},
  author = {Hertkorn, J. and B{\"o}ttcher, F. and Guo, M. and Schmidt, J. N. and Langen, T. and B{\"u}chler, H. P. and Pfau, T.},
  journal = {Phys. Rev. Lett.},
  volume = {123},
  issue = {19},
  pages = {193002},
  numpages = {6},
  year = {2019},
  month = {Nov},
  publisher = {American Physical Society},
  doi = {10.1103/PhysRevLett.123.193002},
  url = {https://link.aps.org/doi/10.1103/PhysRevLett.123.193002}
}

@article{Eto2011,
  title = {Interaction of half-quantized vortices in two-component {Bose-Einstein} condensates},
  author = {Eto, Minoru and Kasamatsu, Kenichi and Nitta, Muneto and Takeuchi, Hiromitsu and Tsubota, Makoto},
  journal = {Phys. Rev. A},
  volume = {83},
  issue = {6},
  pages = {063603},
  numpages = {8},
  year = {2011},
  month = {Jun},
  publisher = {American Physical Society},
  doi = {10.1103/PhysRevA.83.063603},
  url = {https://link.aps.org/doi/10.1103/PhysRevA.83.063603}
}

@article{Hertkorn2024,
  title = {Decoupled sound and amplitude modes in trapped dipolar supersolids},
  author = {Hertkorn, J. and St\"urmer, P. and Mukherjee, K. and Ng, K. S. H. and Uerlings, P. and Hellstern, F. and Lavoine, L. and Reimann, S. M. and Pfau, T. and Klemt, R.},
  journal = {Phys. Rev. Res.},
  volume = {6},
  issue = {4},
  pages = {L042056},
  numpages = {7},
  year = {2024},
  month = {Dec},
  publisher = {American Physical Society},
  doi = {10.1103/PhysRevResearch.6.L042056},
  url = {https://link.aps.org/doi/10.1103/PhysRevResearch.6.L042056}
}

@article{Natale2019,
  title = {Excitation Spectrum of a Trapped Dipolar Supersolid and Its Experimental Evidence},
  author = {Natale, G. and van Bijnen, R. M. W. and Patscheider, A. and Petter, D. and Mark, M. J. and Chomaz, L. and Ferlaino, F.},
  journal = {Phys. Rev. Lett.},
  volume = {123},
  issue = {5},
  pages = {050402},
  numpages = {6},
  year = {2019},
  month = {Aug},
  publisher = {American Physical Society},
  doi = {10.1103/PhysRevLett.123.050402},
  url = {https://link.aps.org/doi/10.1103/PhysRevLett.123.050402}
}

@article{Matthews1999,
  title = {Vortices in a {Bose-Einstein} Condensate},
  author = {Matthews, M. R. and Anderson, B. P. and Haljan, P. C. and Hall, D. S. and Wieman, C. E. and Cornell, E. A.},
  journal = {Phys. Rev. Lett.},
  volume = {83},
  issue = {13},
  pages = {2498--2501},
  numpages = {0},
  year = {1999},
  month = {Sep},
  publisher = {American Physical Society},
  doi = {10.1103/PhysRevLett.83.2498},
  url = {https://link.aps.org/doi/10.1103/PhysRevLett.83.2498}
}

@article{AboShaeer2001,
  author  = {Abo-Shaeer, J. R. and Raman, C. and Vogels, J. M. and Ketterle, W.},
  title   = {Observation of Vortex Lattices in {B}ose-{E}instein Condensates},
  journal = {Science},
  volume  = {292},
  number  = {5516},
  pages   = {476--479},
  year    = {2001},
  publisher = {American Association for the Advancement of Science},
  doi     = {10.1126/science.1060182}
}

@article{Kirkby2024,
  title = {Excitations of a Binary Dipolar Supersolid},
  author = {Kirkby, W. and Lee, Au-Chen and Baillie, D. and Bland, T. and Ferlaino, F. and Blakie, P. B. and Bisset, R. N.},
  journal = {Phys. Rev. Lett.},
  volume = {133},
  issue = {10},
  pages = {103401},
  numpages = {7},
  year = {2024},
  month = {Sep},
  publisher = {American Physical Society},
  doi = {10.1103/PhysRevLett.133.103401},
  url = {https://link.aps.org/doi/10.1103/PhysRevLett.133.103401}
}

@article{Zhou2015,
  title = {In-plane gradient-magnetic-field-induced vortex lattices in spin-orbit-coupled {Bose-Einstein} condensations},
  author = {Zhou, Xiang-Fa and Zhou, Zheng-Wei and Wu, Congjun and Guo, Guang-Can},
  journal = {Phys. Rev. A},
  volume = {91},
  issue = {3},
  pages = {033603},
  numpages = {8},
  year = {2015},
  month = {Mar},
  publisher = {American Physical Society},
  doi = {10.1103/PhysRevA.91.033603},
  url = {https://link.aps.org/doi/10.1103/PhysRevA.91.033603}
}

@article{Samson2016,
  title = {Deterministic creation, pinning, and manipulation of quantized vortices in a {Bose-Einstein} condensate},
  author = {Samson, E. C. and Wilson, K. E. and Newman, Z. L. and Anderson, B. P.},
  journal = {Phys. Rev. A},
  volume = {93},
  issue = {2},
  pages = {023603},
  numpages = {8},
  year = {2016},
  month = {Feb},
  publisher = {American Physical Society},
  doi = {10.1103/PhysRevA.93.023603},
  url = {https://link.aps.org/doi/10.1103/PhysRevA.93.023603}
}

@article{Madison2000,
  title = {Vortex Formation in a Stirred {Bose-Einstein} Condensate},
  author = {Madison, K. W. and Chevy, F. and Wohlleben, W. and Dalibard, J.},
  journal = {Phys. Rev. Lett.},
  volume = {84},
  issue = {5},
  pages = {806--809},
  numpages = {0},
  year = {2000},
  month = {Jan},
  publisher = {American Physical Society},
  doi = {10.1103/PhysRevLett.84.806},
  url = {https://link.aps.org/doi/10.1103/PhysRevLett.84.806}
}

@article{Simula2010,
  title = {Kelvin-Tkachenko waves of few-vortex arrays in trapped {Bose-Einstein} condensates},
  author = {Simula, T. P. and Machida, K.},
  journal = {Phys. Rev. A},
  volume = {82},
  issue = {6},
  pages = {063627},
  numpages = {5},
  year = {2010},
  month = {Dec},
  publisher = {American Physical Society},
  doi = {10.1103/PhysRevA.82.063627},
  url = {https://link.aps.org/doi/10.1103/PhysRevA.82.063627}
}

@article{Mizushima2004,
  title = {Collective Oscillations of Vortex Lattices in Rotating {Bose-Einstein} Condensates},
  author = {Mizushima, T. and Kawaguchi, Y. and Machida, K. and Ohmi, T. and Isoshima, T. and Salomaa, M. M.},
  journal = {Phys. Rev. Lett.},
  volume = {92},
  issue = {6},
  pages = {060407},
  numpages = {4},
  year = {2004},
  month = {Feb},
  publisher = {American Physical Society},
  doi = {10.1103/PhysRevLett.92.060407},
  url = {https://link.aps.org/doi/10.1103/PhysRevLett.92.060407}
}

@article{Baym2003,
  title = {Tkachenko Modes of Vortex Lattices in Rapidly Rotating {Bose-Einstein} Condensates},
  author = {Baym, Gordon},
  journal = {Phys. Rev. Lett.},
  volume = {91},
  issue = {11},
  pages = {110402},
  numpages = {4},
  year = {2003},
  month = {Sep},
  publisher = {American Physical Society},
  doi = {10.1103/PhysRevLett.91.110402},
  url = {https://link.aps.org/doi/10.1103/PhysRevLett.91.110402}
}

@article{Ishino2013,
  title = {Counter-rotating vortices in miscible two-component {Bose-Einstein} condensates},
  author = {Ishino, Shungo and Tsubota, Makoto and Takeuchi, Hiromitsu},
  journal = {Phys. Rev. A},
  volume = {88},
  issue = {6},
  pages = {063617},
  numpages = {8},
  year = {2013},
  month = {Dec},
  publisher = {American Physical Society},
  doi = {10.1103/PhysRevA.88.063617},
  url = {https://link.aps.org/doi/10.1103/PhysRevA.88.063617}
}

@article{Shimodaira2010,
  title = {Connection between rotation and miscibility in a two-component {Bose-Einstein} condensate},
  author = {Shimodaira, Takayuki and Kishimoto, Tetsuo and Saito, Hiroki},
  journal = {Phys. Rev. A},
  volume = {82},
  issue = {1},
  pages = {013647},
  numpages = {6},
  year = {2010},
  month = {Jul},
  publisher = {American Physical Society},
  doi = {10.1103/PhysRevA.82.013647},
  url = {https://link.aps.org/doi/10.1103/PhysRevA.82.013647}
}

@article{Woo2007,
  title = {Dynamics of vortex matter in rotating two-species {Bose-Einstein} condensates},
  author = {Woo, S. J. and Choi, S. and Baksmaty, L. O. and Bigelow, N. P.},
  journal = {Phys. Rev. A},
  volume = {75},
  issue = {3},
  pages = {031604(R)},
  numpages = {4},
  year = {2007},
  month = {Mar},
  publisher = {American Physical Society},
  doi = {10.1103/PhysRevA.75.031604},
  url = {https://link.aps.org/doi/10.1103/PhysRevA.75.031604}
}

@article{Petrov2001,
  title = {Interatomic collisions in a tightly confined {Bose} gas},
  author = {Petrov, D. S. and Shlyapnikov, G. V.},
  journal = {Phys. Rev. A},
  volume = {64},
  issue = {1},
  pages = {012706},
  numpages = {14},
  year = {2001},
  month = {Jun},
  publisher = {American Physical Society},
  doi = {10.1103/PhysRevA.64.012706},
  url = {https://link.aps.org/doi/10.1103/PhysRevA.64.012706}
}

@article{Yoshino2019,
   title={Collective modes of vortex lattices in two-component {Bose–Einstein} condensates under synthetic gauge fields},
   volume={21},
   ISSN={1367-2630},
   url={http://dx.doi.org/10.1088/1367-2630/aaf373},
   DOI={10.1088/1367-2630/aaf373},
   number={1},
   journal={New Journal of Physics},
   publisher={IOP Publishing},
   author={Yoshino, Takumi and Furukawa, Shunsuke and Higashikawa, Sho and Ueda, Masahito},
   year={2019},
   month={jan},
   pages={015001}
}

@article{Oktel2006,
  title = {Tkachenko modes and structural phase transitions of the vortex lattice of a two-component {Bose-Einstein} condensate},
  author = {Ke{\ifmmode \mbox{\c{c}}\else \c{c}\fi{}}eli, M. and Oktel, M. {\"O}.},
  journal = {Phys. Rev. A},
  volume = {73},
  issue = {2},
  pages = {023611},
  numpages = {17},
  year = {2006},
  month = {Feb},
  publisher = {American Physical Society},
  doi = {10.1103/PhysRevA.73.023611},
  url = {https://link.aps.org/doi/10.1103/PhysRevA.73.023611}
}

@article{Polkinghorne2021,
  title = {Two {Nambu-Goldstone} zero modes for rotating {Bose-Einstein} condensates},
  author = {Polkinghorne, Rodney E. S. and Simula, Tapio P.},
  journal = {Phys. Rev. A},
  volume = {104},
  issue = {6},
  pages = {L061301},
  numpages = {6},
  year = {2021},
  month = {Dec},
  publisher = {American Physical Society},
  doi = {10.1103/PhysRevA.104.L061301},
  url = {https://link.aps.org/doi/10.1103/PhysRevA.104.L061301}
}

@article{Roccuzzo2019,
  title = {Supersolid behavior of a dipolar Bose-Einstein condensate confined in a tube},
  author = {Roccuzzo, Santo Maria and Ancilotto, Francesco},
  journal = {Phys. Rev. A},
  volume = {99},
  issue = {4},
  pages = {041601(R)},
  numpages = {6},
  year = {2019},
  month = {Apr},
  publisher = {American Physical Society},
  doi = {10.1103/PhysRevA.99.041601},
  url = {https://link.aps.org/doi/10.1103/PhysRevA.99.041601}
}

@article{Simula2005,
  title = {Observations on Sound Propagation in Rapidly Rotating {Bose-Einstein} Condensates},
  author = {Simula, T. P. and Engels, P. and Coddington, I. and Schweikhard, V. and Cornell, E. A. and Ballagh, R. J.},
  journal = {Phys. Rev. Lett.},
  volume = {94},
  issue = {8},
  pages = {080404},
  numpages = {4},
  year = {2005},
  month = {Mar},
  publisher = {American Physical Society},
  doi = {10.1103/PhysRevLett.94.080404},
  url = {https://link.aps.org/doi/10.1103/PhysRevLett.94.080404}
}

@article{Saito2009,
  title = {Ferrofluidity in a Two-Component Dipolar Bose-Einstein Condensate},
  author = {Saito, Hiroki and Kawaguchi, Yuki and Ueda, Masahito},
  journal = {Phys. Rev. Lett.},
  volume = {102},
  issue = {23},
  pages = {230403},
  numpages = {4},
  year = {2009},
  month = {Jun},
  publisher = {American Physical Society},
  doi = {10.1103/PhysRevLett.102.230403},
  url = {https://link.aps.org/doi/10.1103/PhysRevLett.102.230403}
}

@article{Baym2004,
  title = {Vortex lattices in rapidly rotating {Bose-Einstein} condensates: Modes and correlation functions},
  author = {Baym, Gordon},
  journal = {Phys. Rev. A},
  volume = {69},
  issue = {4},
  pages = {043618},
  numpages = {9},
  year = {2004},
  month = {Apr},
  publisher = {American Physical Society},
  doi = {10.1103/PhysRevA.69.043618},
  url = {https://link.aps.org/doi/10.1103/PhysRevA.69.043618}
}

@article{Coddington2003,
  title = {Observation of Tkachenko Oscillations in Rapidly Rotating {Bose-Einstein} Condensates},
  author = {Coddington, I. and Engels, P. and Schweikhard, V. and Cornell, E. A.},
  journal = {Phys. Rev. Lett.},
  volume = {91},
  issue = {10},
  pages = {100402},
  numpages = {4},
  year = {2003},
  month = {Sep},
  publisher = {American Physical Society},
  doi = {10.1103/PhysRevLett.91.100402},
  url = {https://link.aps.org/doi/10.1103/PhysRevLett.91.100402}
}
\end{document}